\documentclass[aps,prl,reprint,amsmath,amssymb,superscriptaddress,longbibliography]{revtex4-2}
\usepackage[T1]{fontenc}\usepackage{lmodern}
\usepackage{bm,mathrsfs,graphicx}
\usepackage{microtype,placeins}

\makeatletter
\let\auto@bib@innerbib\@empty
\let\auto@bib\@empty
\let\write@bibliographystyle\relax
\makeatother
\newcommand{\dif}{\mathrm{d}}
\newcommand{\rvec}{\bm r}
\newcommand{\kvec}{\bm k}
\newcommand{\lvec}{\bm l}
\newcommand{\Qvec}{\bm Q}
\newcommand{\Kvec}{\bm K}
\newcommand{\qvec}{\bm q}
\newcommand{\zetavec}{\bm\zeta}
\newcommand{\excess}{\mathrm{ex}}
\newcommand{\ideal}{\mathrm{id}}
\newcommand{\chord}{\mathrm{c}}
\newcommand{\wave}{\mathrm{w}}
\begin{document}
\title{Local Wave Representation of Nonlocal Stress in Hard-Sphere Fluids}
\author{Yury A. Budkov}
\email{ybudkov@hse.ru}
\affiliation{Laboratory of Computational Physics, HSE University, Tallinskaya st. 34, 123458 Moscow, Russia}
\affiliation{Frumkin Institute of Physical Chemistry and Electrochemistry, Russian Academy of Sciences, Leninsky Prospect 31-4, 119071 Moscow, Russia}
\author{Yan A. Maliavko}
\affiliation{School of Applied Mathematics, HSE University, Tallinskaya st. 34, 123458 Moscow, Russia}
\author{Nikolai N. Kalikin}
\affiliation{Laboratory of Computational Physics, HSE University, Tallinskaya st. 34, 123458 Moscow, Russia}
\affiliation{Laboratory of Multiscale Modeling of Molecular Systems, G.A. Krestov Institute of Solution Chemistry of the Russian Academy of Sciences, 153045, Akademicheskaya st. 1, Ivanovo, Russia}
\begin{abstract}
We derive an exact local representation of nonlocal stress in Rosenfeld's fundamental measure theory. A constrained free-energy variation gives a symmetric pressure tensor whose nonlocal part is a radial integral of products of derivatives of direct and adjoint wave fields. An explicit double-curl potential with a compactly supported bilinear kernel relates the wave and chord tensors without inversion of the Laplacian. This construction exploits stress gauge freedom while preserving mechanical balance. Colloid benchmarks demonstrate equal net forces and faster full-field reconstruction.
\end{abstract}
\maketitle

Mechanical stresses in inhomogeneous fluids govern interfacial phenomena, solvation forces, colloidal interactions, and adsorption-induced deformation of porous materials~\cite{GorNeimark2011,GorHuberBernstein2017}. A fundamental problem in the statistical mechanics of these systems is to relate spatially nonlocal free-energy functionals to local mechanical stresses. Irving and Kirkwood~\cite{IrvingKirkwood1950} derived a microscopic expression for the stress tensor. Different microscopic definitions can assign different local stresses while yielding the same force density~\cite{SchofieldHenderson1982,Shi2023}.

In classical density functional theory, virtual deformations relate the stress tensor to the free-energy functional: the first-order change in free energy is given by the virtual work of the stress~\cite{BausLovett1990,RomeroPercus1996,BudkovKalikinBrandyshev2024}. For displacements of compact support, integration by parts shows that this work depends only on the divergence of the stress tensor, which
enters the local force balance~\cite{HermannSchmidt2021,Sammuller2023}. Two tensors that give the same virtual work for all such displacements therefore differ by a divergence-free contribution. In atomistic
mechanics, this freedom has been described using the Beltrami representation~\cite{AdmalTadmor2016}. Here we use it to replace spatially nonlocal stress integrals by local expressions in auxiliary fields while preserving the virtual work.

Rosenfeld's fundamental measure theory (FMT)~\cite{Rosenfeld1989,Roth2010} provides a natural setting for addressing this problem. It describes hard-sphere fluids through geometrical weighted densities. Extensions include tensorial measures for crystals~\cite{Tarazona2000} and the White Bear functionals~\cite{Roth2002,HansenGoosRoth2006}. In Ref.~\cite{BudkovKalikin2026}, a pressure tensor was derived by distributing variations of the Rosenfeld weights along straight chords. Even with spectral evaluation of the measures~\cite{Knepley2010}, this construction retains the spatially nonlocal structure of the stress.

To reformulate the stress, we start from the geometry of Rosenfeld's weights. Both the volume and surface weighted densities can be obtained from spherical means of the particle density, whose dependence on radius is governed by the Darboux equation~\cite{John1955}. Schmidt and Jeffrey~\cite{SchmidtJeffrey2007} introduced radial evolution operators for such geometrical weights. To derive the stress, we must also account for how the weighted densities vary under deformation. We therefore impose the radial wave equation
as a constraint in the free-energy functional and introduce an adjoint field as its Lagrange multiplier. The adjoint equation encodes the response of the excess free energy to variations in the weighted densities. A virtual deformation then yields a symmetric pressure tensor whose nonlocal contribution is a radial
integral of products of direct and adjoint field derivatives evaluated at the same position and radius.

We show that the difference between the wave and chord tensors is a double curl, which leaves virtual work unchanged. We construct the corresponding potential explicitly without inverting the Laplacian. Its bilinear kernel is supported on $|\bm{u}|+|\bm{v}|\leq R$, where $\bm{u}$ and $\bm{v}$ are spatial offsets from the observation point and $R$ is the sphere radius.

The wave formulation parallels the use of forward and backward Edwards propagators to describe polymer conformational stress~\cite{BudkovPolymer2026}. Chain connectivity leads to diffusive evolution along the polymer contour, whereas the spherical weights lead to wave evolution in the auxiliary radius. In both cases,
the nonlocal contribution to stress is expressed through local products of auxiliary fields or their derivatives, integrated over the contour or the radius.

We test the mechanical consequences and computational cost for two and three soft colloids. For hard colloids we recover the Asakura--Oosawa limit~\cite{AsakuraOosawa1954,AsakuraOosawa1958} and examine packing effects~\cite{RothEvansDietrich2000,Botan2009}.

\emph{Wave representation of the fundamental measures.---}
Consider a fluid of hard spheres of radius $R$ with number density $\rho(\rvec)$. The excess Helmholtz free energy in the original Rosenfeld theory~\cite{Rosenfeld1989} is $\beta F_{\excess}=\int\dif^3r\,\Phi$, where $\beta=(k_{\mathrm B}T)^{-1}$, $T$ is temperature, $k_{\mathrm B}$ is Boltzmann's constant, and
\begin{align}
\Phi={}&-\frac{S\ln(1-N)}{4\pi R^2}
+\frac{S^2-\qvec^2}{4\pi R(1-N)}\notag\\
&+\frac{S^3-3S\qvec^2}{24\pi(1-N)^2}.
\label{eq:Phi}
\end{align}
The fundamental measures of a one-component fluid are
\begin{equation}
 N=w_3*\rho,\qquad S=w_2*\rho,\qquad \qvec=-\nabla N.
 \label{eq:measures}
\end{equation}
Here $*$ denotes spatial convolution, $w_3(\rvec)=\Theta(R-|\rvec|)$ and $w_2(\rvec)=\delta(R-|\rvec|)$, with $\Theta$ the Heaviside step function and $\delta$ the Dirac delta. We first consider smooth positive density profiles with $N<1$, subject to periodic boundary conditions or sufficiently rapid decay of perturbations at infinity.

Both scalar measures can be obtained from the radius-weighted spherical mean
\begin{equation}
 h(\rvec,a)=\frac{a}{4\pi}\int_{S^2}\dif\Omega_{\bm e}\,
 \rho(\rvec-a\bm e),\qquad 0\leq a\leq R,
 \label{eq:hdef}
\end{equation}
where $\bm e$ is a unit vector and $\dif\Omega_{\bm e}$ is the solid-angle element on $S^2$, with $\int_{S^2}\dif\Omega_{\bm e}=4\pi$. Direct integration gives
\begin{equation}
 N=4\pi\int_0^R\dif a\,a h(\rvec,a),\qquad
 S=4\pi R h(\rvec,R).
 \label{eq:Nh}
\end{equation}
The spherical mean $h/a$ satisfies the Darboux equation~\cite{John1955}. In three dimensions, rewriting this equation in terms of $h$ eliminates the first radial derivative. The limit $h/a\to\rho$ as $a\to0$ determines the initial conditions. We thus obtain
\begin{equation}
 (\partial_a^2-\nabla^2)h=0,\quad
 h|_0=0,\quad h_a|_0=\rho.
 \label{eq:h}
\end{equation}
Here and below, $X|_0\equiv X(\rvec,0)$, $X|_R\equiv X(\rvec,R)$, and $X_a\equiv\partial_a X$. Equation~\eqref{eq:h}, including its initial conditions, is derived in Sec.~S1 of the Supplemental Material (SM)~\cite{SM}.

\begin{figure*}[!t]
\centering
\includegraphics[width=.88\textwidth]{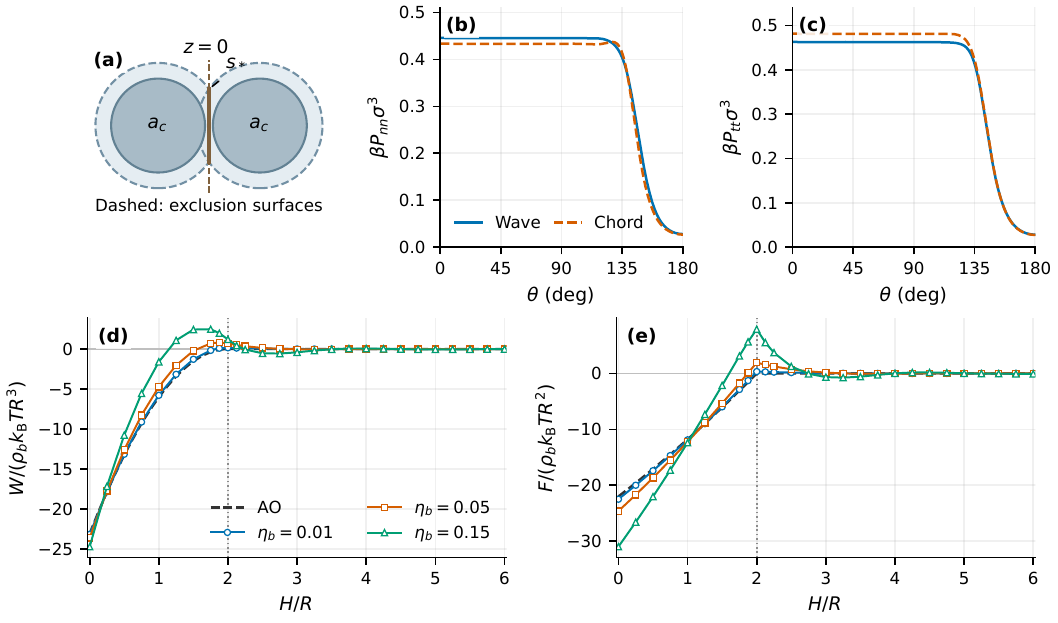}
\caption{Pair of colloids of radius $a_c=3R$. (a) Cross section showing the exclusion surfaces and the radius $s_*$ of their intersection with the midplane. (b) Normal and (c) polar tangential pressure on shells of radius $4.35R$ around the soft colloids at $H=0.5R$ and $\eta_b=0.15$, with solvent diameter $\sigma=2R$. Profiles are averaged over 64 azimuths and both shells, with $\theta$ measured from each colloid's outward axial direction. (d) Interaction potential $W$ and (e) contact force $F$ for hard colloids, with the Asakura--Oosawa (AO) predictions. Symbols mark the 27 calculated gaps at each density. The vertical line marks $H=2R$, where overlap ends.}
\label{fig:pair}
\end{figure*}

\emph{Wave stress tensor.---}
Introduce the thermodynamic fields
\begin{equation}
 \zetavec=\Phi_{\qvec},\qquad A=\Phi_N+\nabla\cdot\zetavec,\qquad
 \chi=\Phi_S.
 \label{eq:sources}
\end{equation}
Subscripts on $\Phi$ denote partial derivatives with respect to its arguments. Since $\qvec=-\nabla N$, a variation of $N$ also changes $\qvec$. Integrating the resulting gradient term by parts gives $\beta\delta F_{\excess}=\int\dif^3r\,(A\,\delta N+\chi\,\delta S)$. Substituting $\delta N=w_3*\delta\rho$ and $\delta S=w_2*\delta\rho$ then yields the excess chemical potential $\mu_{\excess}=\delta F_{\excess}/\delta\rho$:
\begin{equation}
 \beta\mu_{\excess}=w_3*A+w_2*\chi.
 \label{eq:muex}
\end{equation}
To derive the stress by virtual deformation, we treat $h$ as an independent field and evaluate $\Phi$ using the measures reconstructed from $h$ by Eq.~\eqref{eq:Nh} and $\qvec=-\nabla N$. We introduce a Lagrange multiplier $g(\rvec,a)$ to enforce the wave equation and the condition $h_a|_0=\rho$ in Eq.~\eqref{eq:h}, leading to the extended functional
\begin{align}
 \mathcal I={}&\beta F_{\ideal}[\rho]+\int\dif^3r\,
 [\Phi+\rho g(\rvec,0)]\notag\\
 &+\int\dif^3r\int_0^R\dif a\,
 (g_a h_a-\nabla g\cdot\nabla h),
 \label{eq:I}
\end{align}
with $\beta F_{\ideal}=\int\dif^3r\,\rho[\ln(\rho\Lambda^3)-1]$ and $\Lambda$ the thermal wavelength. The values $h|_0=0$ and $g|_R=0$ are fixed. Variation with respect to $g$ gives Eq.~\eqref{eq:h}. Variation with respect to $h$ gives
\begin{align}
 (\partial_a^2-\nabla^2)g&=4\pi a A,\notag\\
 g|_R&=0,\qquad g_a|_R=-4\pi R\chi.
 \label{eq:g}
\end{align}
At stationarity with respect to $h$ and $g$ for a given $\rho$, $\mathcal I=\beta F$, where $F=F_{\ideal}+F_{\excess}$. The adjoint field at $a=0$ is $g(\rvec,0)=\beta\mu_{\excess}(\rvec)$ (see End Matter and SM, Sec.~S2).

Under a virtual displacement $\rvec\mapsto\rvec+\bm u(\rvec)$, particle conservation requires $\delta\rho=-\partial_i(\rho u_i)$ in spatial coordinates. Repeated Cartesian indices are summed. Here $\partial_i\equiv\partial/\partial r_i$ and $\delta_{ij}$ is the Kronecker delta. We use the pressure tensor convention (minus the Cauchy stress)
\begin{equation}
 \delta F=-\int\dif^3r\,P_{ij}\partial_j u_i.
 \label{eq:work}
\end{equation}
To evaluate this variation, we use the undeformed position $\rvec$ to label each displaced fluid element (material coordinates). The deformation changes the volume element and the spatial scalar products, while particle conservation fixes the change in density. Since the extended functional \eqref{eq:I} is stationary with respect to $h$ and $g$, their implicit variations do not contribute to first order. The explicit variation then gives
\begin{equation}
 \beta P_{ij}^{\wave}=(\rho-\Phi)\delta_{ij}+\zeta_i q_j+W_{ij},
 \label{eq:P}
\end{equation}
where
\begin{align}
 W_{ij}=\int_0^R\dif a\,\big[&\delta_{ij}(\nabla g\cdot\nabla h-g_a h_a)\notag\\
 &-\partial_i g\,\partial_j h-\partial_j g\,\partial_i h\big].
 \label{eq:W}
\end{align}
Symmetry follows from $W_{ij}=W_{ji}$ and the proportionality of $\zetavec$ to $\qvec$. Taking the divergence and using both wave equations and their boundary conditions gives
\begin{equation}
 \partial_j P_{ij}^{\wave}
 =k_{\mathrm B}T\partial_i\rho+\rho\partial_i\mu_{\excess}.
 \label{eq:balance}
\end{equation}
Equation~\eqref{eq:balance} holds for any admissible density profile
(SM, Sec.~S4). At equilibrium in an external potential $V_{\rm ext}$,
the density satisfies
$k_{\mathrm B}T\ln(\rho\Lambda^3)+\mu_{\excess}+V_{\rm ext}=\mu_b$,
where $\mu_b$ is the reservoir chemical potential. Taking the
gradient gives the equilibrium force balance
$\partial_j P_{ij}^{\wave}=-\rho\partial_i V_{\rm ext}$.

The homogeneous limit provides a separate check of the pressure.
For a uniform fluid, $h=a\rho$ and
$W_{ij}=\rho\beta\mu_{\excess}\delta_{ij}$. Equation~\eqref{eq:P}
then gives the Percus--Yevick compressibility pressure
$\beta p=\rho(1+\eta+\eta^2)/(1-\eta)^3$, where
$\eta=4\pi R^3\rho/3$. A subscript $b$ denotes a reservoir value.

\emph{Gauge equivalence.---}
The chord tensor~\cite{BudkovKalikin2026} differs from Eq.~\eqref{eq:P} only by replacing $W_{ij}$ with
\begin{align}
 C_{ij}={}&-\sum_{\nu=2,3}\int_0^1\dif\lambda\int\dif^3s\,
 s_i\partial_{s_j}w_\nu(\bm s)\notag\\
 &\times\rho(\rvec-\lambda\bm s)f_\nu(\rvec+(1-\lambda)\bm s),
 \label{eq:C}
\end{align}
where $f_3=A$, $f_2=\chi$, and the derivatives are distributional (SM, Sec.~S10). Both tensors satisfy Eq.~\eqref{eq:balance}. Their difference is therefore divergence-free, but this alone says nothing about the range of a gauge potential.

Both nonlocal terms are bilinear in $\rho$ and $f_\nu$. With $\widehat f(\kvec)=\int\dif^3r\,e^{-i\kvec\cdot\rvec}f(\rvec)$ and $k=|\kvec|$, the weight transforms $\widehat w_\nu(\kvec)=\omega_\nu(k^2)$ read
\begin{equation}
 \omega_3(k^2)=4\pi\frac{\sin kR-kR\cos kR}{k^3},\quad
 \omega_2(k^2)=4\pi R\frac{\sin kR}{k}.
 \label{eq:formfactors}
\end{equation}
The zero modes are understood by continuity.

Modes $\kvec$ of $\rho$ and $\lvec$ of $f_\nu$ contribute at $\Qvec=\kvec+\lvec$. The chord interpolates between $-\lvec$ and $\kvec$, whereas radial integration of the waves interpolates between their squared lengths (SM, Sec.~S5). Setting $\Kvec=(\kvec-\lvec)/2$ and $\tau=\lambda-1/2$ gives the respective arguments
\begin{align}
 s_c&=|\lambda\kvec-(1-\lambda)\lvec|^2
     =|\Kvec+\tau\Qvec|^2,\notag\\
 s_w&=\lambda k^2+(1-\lambda)l^2,\notag\\
 s_w-s_c&=(1/4-\tau^2)Q^2,
 \qquad |\tau|\leq 1/2.
 \label{eq:interpolation}
\end{align}
\begin{figure*}[!t]
\centering
\includegraphics[width=.88\textwidth]{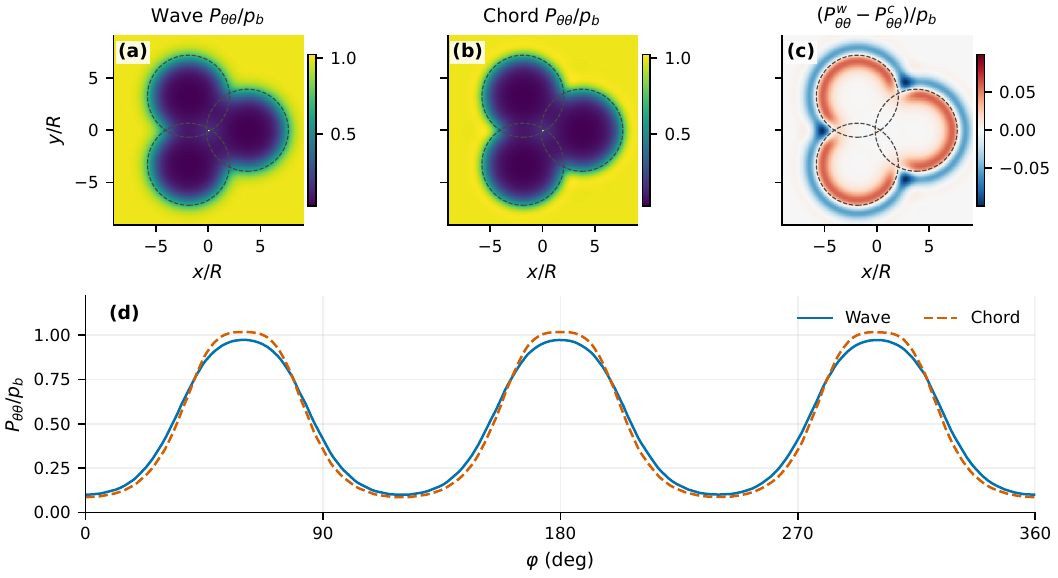}
\caption{Local stresses for three identical soft colloids at the vertices of an equilateral triangle, $a_c=3R$, $H/R=0.5$, $\eta_b=0.15$, $\varepsilon/R=0.4$, and $V_0=k_{\mathrm B}T$ (wall width $\varepsilon$ and energy scale $V_0$). (a)--(c) Polar tangential pressure and the difference of the two representations in the plane $z=0.8R$, in a spherical basis centered at the triangle centroid. Dashed circles are sections of the nominal spheres of radius $b$. (d) Variation of $P_{\theta\theta}/p_b$ with the azimuthal angle $\varphi$ along a circle of radius $6R$ centered on the $z$ axis in the same plane.}
\label{fig:triple}
\end{figure*}

The factor $Q^2$ in Eq.~\eqref{eq:interpolation} enters the $K_iK_j$ coefficient of the kernel difference through $\omega_\nu'(s_w)-\omega_\nu'(s_c)$. This factorization, together with the transversality of the difference, gives a double-curl representation whose potential is regular at $\Qvec=0$ (End Matter and SM, Sec.~S6):
\begin{equation}
 D_{ij}\equiv\beta(P_{ij}^{\wave}-P_{ij}^{\chord})
 =\varepsilon_{i\ell m}\varepsilon_{jkn}\partial_\ell\partial_k\Psi_{mn},
 \label{eq:doublecurl}
\end{equation}
where $\varepsilon_{ijk}$ is the Levi-Civita symbol. The symmetric gauge potential $\Psi_{mn}$ takes the form
\begin{align}
 \Psi_{mn}(\rvec)&=\sum_{\nu=2,3}\int_{\kvec}\int_{\lvec}
 e^{i\Qvec\cdot\rvec}\widehat\rho(\kvec)\widehat f_\nu(\lvec)
 \mathscr S_{mn}^{(\nu)},\notag\\
 \mathscr S_{mn}^{(\nu)}&=\mathcal F_\nu K_mK_n
 -(\mathcal G_\nu+K^2\mathcal F_\nu)\delta_{mn}.
 \label{eq:Psi}
\end{align}
Here $\int_{\kvec}=\int\dif^3k/(2\pi)^3$, or $V^{-1}\sum_{\kvec}$ in a periodic volume $V$,
and $\mathcal F_\nu,\mathcal G_\nu$ are given by Eq.~\eqref{eq:FG}.

The construction requires no inverse Laplacian. The real-space kernel coupling $\rho(\rvec-\bm u)$ and $f_\nu(\rvec-\bm v)$ vanishes for $|\bm u|+|\bm v|>R$ (End Matter and SM, Sec.~S7). This bound treats the inputs as independent. Since $f_\nu[\rho]$ itself samples a neighborhood of radius $R$, the dependence on $\rho$ can extend to $2R$.

The double curl preserves virtual work for compactly supported displacements and net forces on closed surfaces with well-defined tractions. Local tractions, however, may differ. For periodic tensors, the zero Fourier mode of the double curl vanishes, so the cell averages also coincide. This does not follow from equal divergence alone.

\emph{Colloidal interactions.---}
We consider colloids of radius $a_c=3R$ in a hard-sphere solvent.
The surface-to-surface gap is $H=d-2a_c$, where $d$ is the
center-to-center separation.

\textit{Soft colloids.}
We compare the wave and chord tensors for a pair and an equilateral
triplet with smooth repulsive colloid--solvent potentials of width
$\varepsilon=0.4R$ and energy scale $V_0=k_{\mathrm B}T$. For each
configuration, both tensors are reconstructed from the same
stationary density obtained on a periodic tetrahedral mesh and
transferred to a $224^3$ fast Fourier transform (FFT) grid
(SM, Secs.~S11--S13).

For the pair [Figs.~\ref{fig:pair}(b) and \ref{fig:pair}(c)],
the normal and polar tangential pressures differ locally between
representations. For the triplet (Fig.~\ref{fig:triple}), differences
in $P_{\theta\theta}$ approach $0.1p_b$ near the surfaces. Yet with
refined quadratures, the root-mean-square (rms) differences in net
force between the two tensors are $1.11\times10^{-7}$ and
$8.59\times10^{-8}$ for the pair and triplet, respectively, in units
of $k_{\mathrm B}T/R$, consistent with Eq.~\eqref{eq:doublecurl}.

As a separate check, we compare the forces extracted from the
pressure tensors using localization windows with those computed
directly from the colloid--solvent potentials. The transferred
density need not satisfy pointwise mechanical equilibrium on the FFT
grid. Accounting for the integrated force-density residual reduces
the rms discrepancies from $1.82\times10^{-3}$ and $2.79\times10^{-3}$
to below $4.1\times10^{-7}$ in the same units for both configurations
and both tensors. This tests mechanical balance at fixed density
(SM, Sec.~S13).

\textit{Hard colloids.}
For a pair with hard exclusion radius $b=a_c+R$, mechanical balance
relates the contact force to the integral of the excess normal
pressure over the midplane [Fig.~\ref{fig:pair}(a) and
Eq.~\eqref{eq:midplane}]. In the dilute limit, the ideal-gas pressure
deficit on the excluded disk gives the Asakura--Oosawa (AO) force,
Eq.~\eqref{eq:AOforce}.

At finite reservoir packing fraction $\eta_b$, we compute the force
from the contact density and the interaction potential from the
volume-corrected grand potential
[Figs.~\ref{fig:pair}(d) and \ref{fig:pair}(e)].
Both approach the AO predictions as $\eta_b$ decreases.
Solvent packing induces repulsion near $H=2R$ and weak force
oscillations at larger gaps.

\begin{figure*}[!t]
\centering
\includegraphics[width=.88\textwidth]{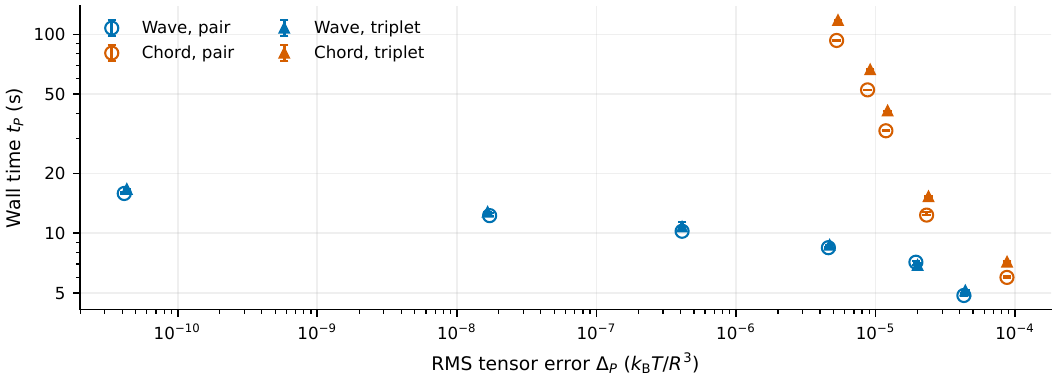}
\caption{Wall time $t_P$ to reconstruct the full pressure tensor from a given density versus the absolute rms tensor error $\Delta_P$ (SM, Sec.~S14). The soft pair and triplet use $1{,}144{,}591$ and $1{,}457{,}385$ output nodes on their respective $224^3$ auxiliary FFT grids. Markers and bars show the median and interquartile range of three timings per setting.}
\label{fig:cost}
\end{figure*}

\emph{Computational cost.---}
The chord method integrates over length and angles at each output point. The wave method propagates fields spectrally over the entire grid. The timing includes field preparation and tensor assembly but excludes density minimization and force integration. Figure~\ref{fig:cost} compares full-tensor reconstruction at identical output nodes. Because local pressures differ, we measure each rms error $\Delta_P$ against a refined reference for that representation at fixed density and spatial resolution (SM, Sec.~S14).

Among the tested quadratures at a common tolerance of $\Delta_P\leq 10^{-5}k_{\mathrm B}T/R^3$, the wave method reduces the minimum median reconstruction time from 52.59 to 8.47~s for the pair and from 66.52 to 8.74~s for the triplet, corresponding to speedups of 6.2 and 7.6, respectively. The relative efficiency of the two methods depends on both the required accuracy and the number of spatial points at which the tensor is evaluated.

\emph{Conclusion.---}
A direct wave field and its adjoint give an exact local description of nonlocal stress in an extended space. The finite-range double curl connecting this representation to the chord tensor explains how distinct local pressures preserve the same mechanical balance. For dense sampling in our colloidal benchmarks, this freedom substantially reduces reconstruction time. Extending the construction to other radial weights requires establishing the range of the corresponding gauge potential.


\FloatBarrier
\begingroup
\interlinepenalty=10000

\endgroup

\onecolumngrid
\clearpage
\twocolumngrid
\appendix
\section*{End Matter}
\emph{Variational derivation.---}
Integration by parts in Eq.~\eqref{eq:I}, with $h|_0$ and $g|_R$ fixed, gives the direct and adjoint equations. On the direct solution the wave integral is $-\int\dif^3r\,\rho g(0)$, so $\mathcal I=\beta F$. Its $\rho$ derivative at stationary $h,g$ is $\ln(\rho\Lambda^3)+g(0)$. Thus $g(0)=\beta\mu_{\excess}$.

For $E_{ij}=\partial_j u_i$, the volume Jacobian $J$ and inverse metric $G^{ij}$ vary as $\delta J=E_{kk}$ and $\delta G^{ij}=-E_{ij}-E_{ji}$. At fixed stationary fields in material coordinates, $J\rho_{\rm def}=\rho$ and $a,R$ are unchanged. The ideal term, the local excess term and the wave integral give, respectively,
\begin{align*}
 \beta\delta F={}&-\int\dif^3r\,\rho E_{kk}\\
 &+\int\dif^3r\,(\Phi\delta_{ij}-\zeta_iq_j)E_{ij}\\
 &-\int\dif^3r\,W_{ij}E_{ij}.
\end{align*}
$J\rho_{\rm def}g(0)$ is invariant. The second line follows from $\qvec^2=G^{ij}q_iq_j$. The last follows by varying $J(g_ah_a-G^{ij}\partial_i g\partial_j h)$. Comparing with Eq.~\eqref{eq:work} gives the pressure tensor. See SM, Secs.~S2--S3.

\emph{Mechanical balance.---}
Denote the integrand in Eq.~\eqref{eq:W} by $\mathcal T_{ij}$. The wave equations give
\begin{equation}
 \partial_j\mathcal T_{ij}=-\partial_a(h_a\partial_i g+g_a\partial_i h)
 +4\pi aA\partial_i h.
 \label{eq:current}
\end{equation}
The radial boundary terms yield $\rho\partial_i(\beta\mu_{\excess})+\chi\partial_iS$, and the source term gives $A\partial_iN$. The divergence of the local part is $\partial_i\rho-A\partial_iN-\chi\partial_iS$, proving Eq.~\eqref{eq:balance}. For radial weights $s_i\partial_{s_j}w_\nu=s_j\partial_{s_i}w_\nu$. Thus in the chord integral we can use $s_j\partial_j=-\partial_\lambda$ on the shifted product. Integration by parts gives $\partial_j C_{ij}=\partial_j W_{ij}$ (SM, Secs.~S4--S5).

\emph{Gauge potential.---}
Write $\bm c_\tau=\Kvec+\tau\Qvec$ and $c=1/4-\tau^2$. Transforming the chord and wave terms gives
\begin{align*}
 \mathscr C_{ij}^{(\nu)}={}&\int_{-1/2}^{1/2}\dif\tau\,
 [\delta_{ij}\omega_\nu(s_c)+2c_{\tau,i}c_{\tau,j}\omega_\nu'(s_c)],\\
 \mathscr W_{ij}^{(\nu)}={}&\tfrac12[\omega_\nu(k^2)+\omega_\nu(l^2)]\delta_{ij}\\
 &+(2K_iK_j-\tfrac12Q_iQ_j+\tfrac12Q^2\delta_{ij})J_\nu,
\end{align*}
where $J_\nu=\int_{-1/2}^{1/2}\dif\tau\,\omega_\nu'(s_w)$. Primes denote derivatives with respect to the scalar argument. Since $s_w-s_c=cQ^2$, the coefficients of $K_iK_j$ and $Q_iQ_j$ in the difference are $Q^2\mathcal F_\nu$ and $-\mathcal G_\nu$, with
\begin{align}
 \mathcal F_\nu&=2\int_{-1/2}^{1/2}\dif\tau\,c\int_0^1\dif u\,
 \omega_\nu''(s_c+ucQ^2),\notag\\
 \mathcal G_\nu&=\int_{-1/2}^{1/2}\dif\tau\,
 [\tfrac12\omega_\nu'(s_w)+2\tau^2\omega_\nu'(s_c)].
 \label{eq:FG}
\end{align}
Both kernels have contraction $k_i\omega_\nu(k^2)+l_i\omega_\nu(l^2)$ with $Q_j$. Hence transversality fixes the remaining coefficients for noncollinear $\Kvec,\Qvec$, and continuity extends the result to all modes:
\begin{align*}
 \mathscr W_{ij}^{(\nu)}-\mathscr C_{ij}^{(\nu)}={}&
 (\mathcal G_\nu+K^2\mathcal F_\nu)(Q^2\delta_{ij}-Q_iQ_j)\\
 &-\mathcal F_\nu(\Qvec\times\Kvec)_i(\Qvec\times\Kvec)_j.
\end{align*}
This is the Fourier double curl of $\mathscr S_{mn}^{(\nu)}$ in Eq.~\eqref{eq:Psi}. See SM, Secs.~S5--S6.

For $\lambda=1/2+\tau$ and $0\leq u\leq1$, the intermediate argument $s=s_c+ucQ^2$ is the squared length of $(\lambda\kvec-(1-\lambda)\lvec,\sqrt{uc}\,\Qvec)$ for real wave vectors. Continuing the dot products bilinearly gives $|\operatorname{Im}\sqrt{s}|\leq\max(|\operatorname{Im}\kvec|,|\operatorname{Im}\lvec|)$ (SM, Sec.~S7). The entire weight transforms and their derivatives then yield
\begin{equation*}
 |\mathscr S_{mn}^{(\nu)}|\leq C(1+R|\kvec|+R|\lvec|)^2
 e^{R\max(|\operatorname{Im}\kvec|,|\operatorname{Im}\lvec|)}.
\end{equation*}
Here $C$ is independent of the complex modes. The exponent is the support function of $|\bm u|+|\bm v|\leq R$. Paley--Wiener--Schwartz~\cite{Hormander1990} gives the support bound, preserved by differentiation. SM, Sec.~S7, also gives a geometric proof using projections of spherical measures.

\emph{Hard-colloid forces.---}
Extend the density by zero outside the accessible domain $\mathcal A$, writing $\rho=\mathbf1_{\mathcal A}\rho_+$ with bounded Lipschitz $\rho_+$ on $\mathcal A$, $N\leq1-\delta_0$ ($\delta_0>0$), and exclusion radius $b>R$. At contact, $\nabla\rho$ has a surface term $\rho_c\bm n\delta_\Sigma$, where $\rho_c$ is the contact trace, $\bm n$ points into the liquid and $\delta_\Sigma$ is the exposed surface measure. The convolution of full spherical shells of radii $a\leq R$ and $b$ has density $2\pi ab/r$ on $b-a<r<b+a$ ($r=|\rvec|$), zero elsewhere. Since $b-R>0$, convolution with the bounded contact density gives bounded derivatives of the weighted densities entering $A$ and $\nabla\chi$. Smoothing $\rho$ gives convergent sources. Energy estimates for the wave fields and the coordinate-space chord integral then give local $L^1$ convergence of the respective stresses (SM, Secs.~S8 and S10). The balance holds in the distributional limit. Equilibrium of $\rho_+$ alone cancels the regular terms, leaving $\partial_jP_{ij}=k_{\mathrm B}T\rho_c n_i\delta_\Sigma$.

On the exposed right sphere $\Sigma_2$, $n_z\geq-d/(2b)$, hence $z\geq0$. The contact force is $\bm F_2=-k_{\mathrm B}T\int_{\Sigma_2}\rho_c\bm n\dif S$. Integrating the balance over the right half-space with Gauss--Green traces and vanishing remote excess-pressure flux gives
\begin{equation}
 F_{2z}^{\wave,\chord}=\int_{\mathbb R^2}\dif x\,\dif y\,
 [P_{zz}^{\wave,\chord}(x,y,0)-p_b].
 \label{eq:midplane}
\end{equation}
In the regular dilute limit, $\beta P_{ij}=\rho\delta_{ij}+O(\rho_b^2)$. The leading pressure deficit is confined to the excluded disk, giving
\begin{equation}
 \beta F_{2z}=-\pi\rho_b(b^2-d^2/4)_++O(\rho_b^2),
 \label{eq:AOforce}
\end{equation}
where $(x)_+=\max(x,0)$. The contact integral controls the remainder (SM, Sec.~S9). This recovers the Asakura--Oosawa limit~\cite{AsakuraOosawa1954,AsakuraOosawa1958}.

\end{document}